# Grounding and power supply for the readout electronics of the JUNO experiment

**Lei Fan**[a], **Xiaoshan Jiang**[a, 1], **Zheng Wang**[a, 1], **Xiaonan Li**[a], **Shudong Zhao**[a], **Yangfu Wang**[a], **Jun Hu**[a], **Zhe Ning**[a], **Yunhua Sun**[a], **Xiongbo Yan**[a], **Alberto Garfagnini**[b], **Miao He**[a], **Jilei Xu**[a], **Cédric Cerna**[c], **Juan Pedro Ochoa-Ricoux**[d], **Ignacio Jeria**[e]

[a] *Institute of High Energy Physics, Beijing, China*

[b] *Dipartimento di Fisica e Astronomia dell’Università di Padova and INFN Sezione di Padova, Padova, Italy*

[c] *Univ. Bordeaux, CNRS, CENBG, UMR 5797, F-33170 Gradignan, France*

[d] *Department of Physics and Astronomy, University of California, Irvine, CA 92697, USA*

[e] *Pontificia Universidad Católica de Chile, Santiago, Chile*

*E-mail:* jiangxs@ihep.ac.cn , wz@ihep.ac.cn

ABSTRACT: The Jiangmen Underground Neutrino Observatory (JUNO) is the state-of-the-art large liquid scintillator detector for neutrino physics in operation in southern China. A distinguishing aspect of JUNO is that the readout electronics has been installed very close to the photomultiplier tubes (PMTs), therefore 6881 water-tight boxes, containing the front-end and read-out electronics, are installed directly on the PMT supporting structure, under water. The grounding scheme and design of the low-voltage power supply are presented in this contribution. Adopting a separated power supply and grounding scheme can effectively isolate the PMT readout system from other systems. By employing this method, the interference from other systems on PMT electronics can be reduced.

# Contents

# 1.Introduction

The Jiangmen Underground Neutrino Observatory (JUNO) is a large-scale, liquid scintillator based neutrino experiment with multiple physics goals including the neutrino mass hierarchy, a precise measurement of neutrino oscillation parameters, the possibility of detecting neutrinos from a supernova, the Sun, and the Earth [1][2][3][4].The JUNO design requirements posed major technological challenges for instance to the design and construction of the Central Detector (CD), which contains a large volume and target mass (20 kt liquid scintillator, LS), providing an excellent energy resolution (3% at 1 MeV), a high light transmittance, the largest possible photomultiplier (PMT) coverage, and the lowest possible radioactive background [5].

The initial design of the large PMT-electronics and the following R&D program were driven by JUNO's most important requirement: keep the detector energy resolution below 3% at 1 MeV, and reduce the uncertainty on the energy scale below 1%. For the JUNO electronics it meant developing a readout system able to measure the PMT output charge with 10% precision at 1 photoelectron (PE), and to achieve an excellent linearity over a dynamic range spanning from 1 PE to several hundred PEs [6][7].

# 2.JUNO electronics

The electronics modules have been housed in high pressure-resistant, watertight boxes installed at a maximum water depth of 43 m, making it impossible to repair or access them after installation. As JUNO is expected to collect data for over 30 years, the reliability of the readout electronics has been one of the main concerns, which translated into a careful selection of the electronic components in order to stay below a maximum failure rate of 0.5% over 6 years of operation [8].

JUNO's electronics include: the small PMT (3-inch PMTs) readout electronics deployed in 200 underwater boxes, whose structure is shown in Figure 1; the large PMT (20-inch PMTs) readout electronics consisting of 5878 underwater boxes; the Water Cherenkov Detector (WCD) readout electronics consisting of 803 underwater boxes. The small PMT system provides a linear reference for calibrating any instrumental non-linearities in the charge response of the large PMT system. A scheme of the large PMT readout electronics used in the CD and WCD is shown in Fig. 2.

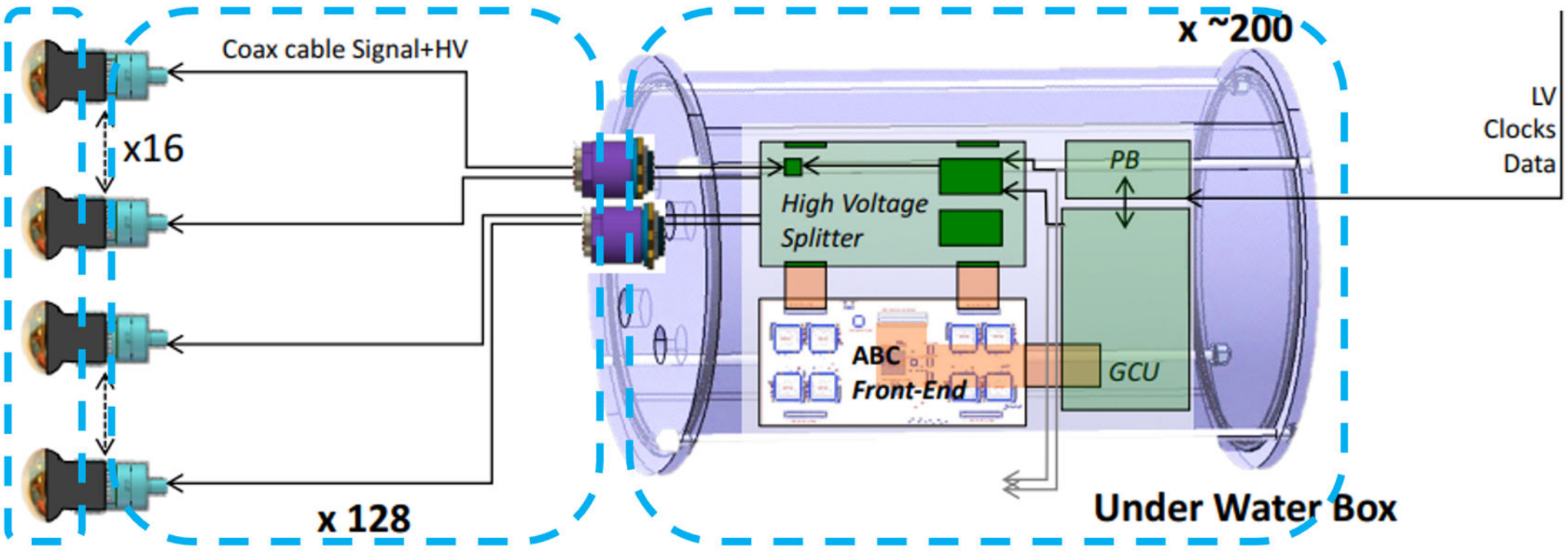

**Fig. 1** Small PMT readout electronics

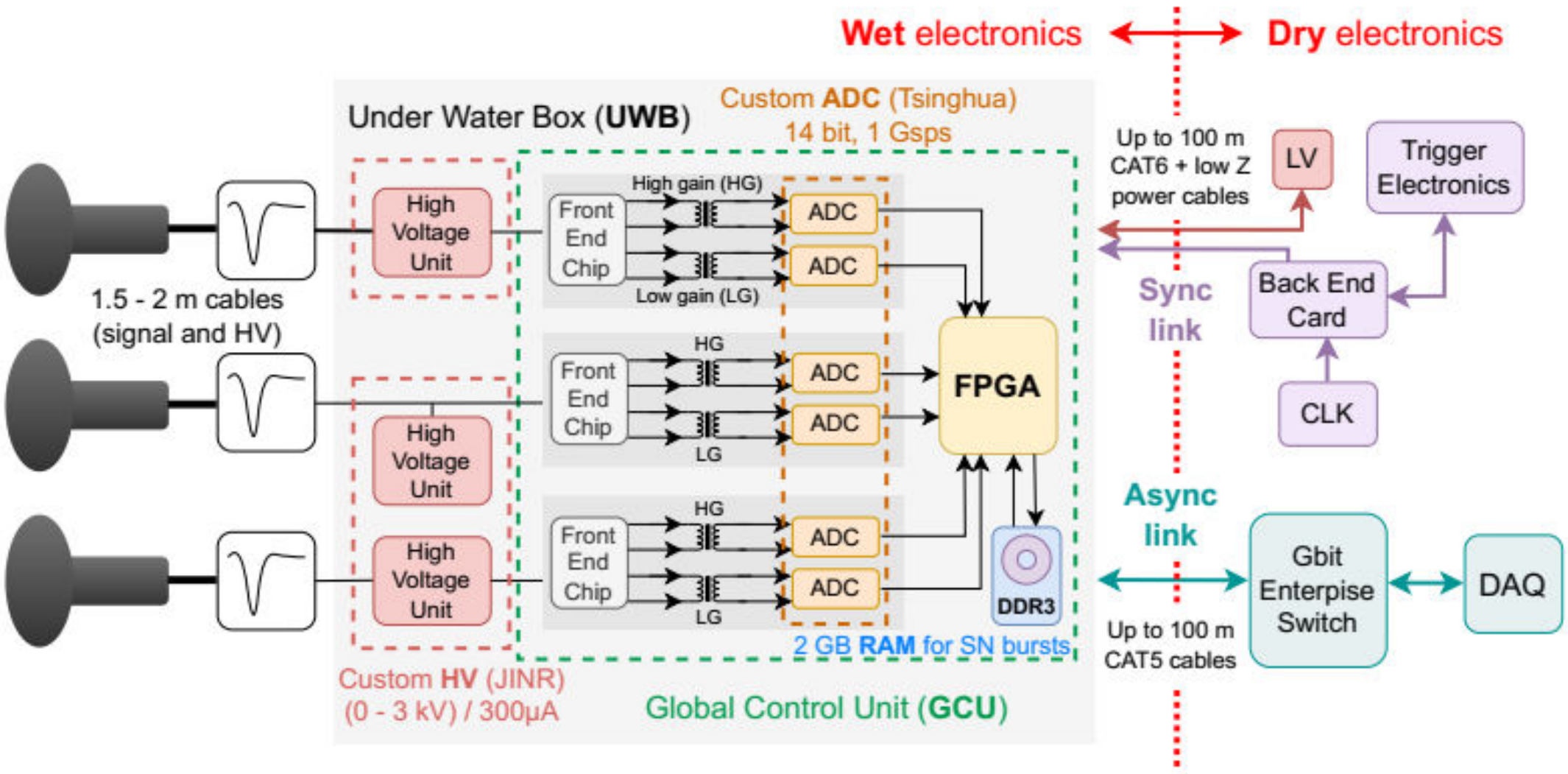

**Fig. 2** CD and VETO PMT readout electronics

JUNO's electronics can be divided into two main parts according to their working structure: the front-end, located very close to the PMT output, this part works underwater and can be called wet electronics including underwater electronics boxes and bellows; and the dry electronics, installed in the underground electronics rooms at JUNO, and consisting of the back-end card, trigger, low-voltage power supply, the data acquisition and control system. A high-voltage unit, a global control unit, and other electronic circuits are installed in an underwater electronic box. The low-voltage power supply in the electronics rooms supplies power to the underwater electronic box through a pair of wires. In addition to providing 36 V DC voltage for wet electronics, the low-voltage power supply chassis and reference ground are also connected to the local grounding in the electronics room. All PMT readout electronics have separated grounding and power supply, which is different from other systems [9].

## 3.Grounding and electric power

A stainless-steel structure with a diameter of 40.1 m, surrounding the central detector bears almost all load and supports the acrylic vessel, the PMTs, the front-end electronics, the Earth's magnetic field compensation coils, and the panels which optically separate the CD from the WCD. The stainless steel is a frame structure made of H-beams. All the "dry" electronics have been installed in the experimental hall above the detector water pool in the electronics rooms #1 and #2. In the electronics rooms, copper mesh belts have been embedded under the pavement to provide a grounding connection to the readout electronics. The steel structure is rooted on the concrete floor of the water pool and connected to the grounding of the electronics room through several long copper strips. Approximately 1000 tons of rebars have been used underground and on the walls of the pool providing a connection between the stainless-steel structure and the electronics room grounding. This grounding is named "clean grounding". The clean ground consists of rebars for the concrete wall and the water pool floor, and the copper strips running underneath the electronics room floor. This clean steel mesh is all sealed in cement and completely separated from the steel bars of other buildings. A scheme of the grounding and electric power is shown in Fig. 3.

PMT readout system includes switch, low-voltage power supply and back-end card (BEC). The chassis ground of PMT readout equipment and the ground of low-voltage power supply are connected to the clean grounding. The PMT electronics are referenced to ground at the power supply side. Low-voltage power supply provides 36 V to global control unit (GCU) through a pair of wires. One wire provides 36V voltage, and the other wire is connected to the clean grounding as a current return. The low-voltage cables are unshielded cables with a resistance of less than 2 ohms per 100 meters. The length of the cable varies from 42 meters to 100 meters. The LDO chip on the GCU circuit board has a sufficiently large input range to overcome the voltage drop on the cable and provide stable voltage to the electronics.

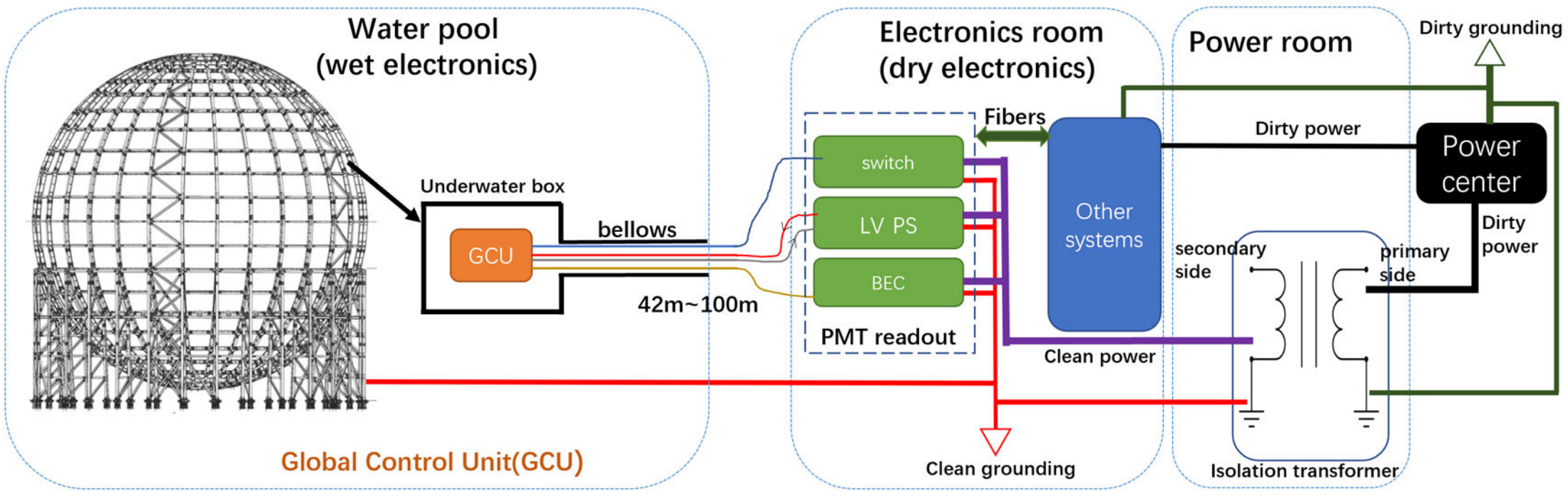

**Fig.3** Grounding and power at JUNO

Each electronics room has an adjacent power room housing an isolation transformer. A 220 V AC power line is provided to the isolation transformer and other system equipment. This power is named dirty power. The dirty power is used by the Detector Control System (DCS), Data Acquisition (DAQ) servers, the Calibration System, the network switches, and the Top Tracker and magnetic field compensation coils system. The isolation transformer supplies 220 V AC power line to the PMT readout electronics system, and therefore it is decoupled from the other systems and labelled as clean power. The primary side of the isolation transformer is connected to the dirty grounding, and the secondary is connected to a clean grounding. Fiber optics are used for communication between the PMT readout electronics and other systems with separate isolated power and ground. Dirty ground and power are also used for the experimental hall air-conditioning, and to provide power to the high-power water pump and the other common operating equipment. The installed capacity of the clean supply is 345 kW, and the installed capacity of dirty supply is 117 kW. Using a separated power supply and grounding for the PMT readout systems can reduce the electronics noise and minimize the interference with other systems in the experimental hall [10].

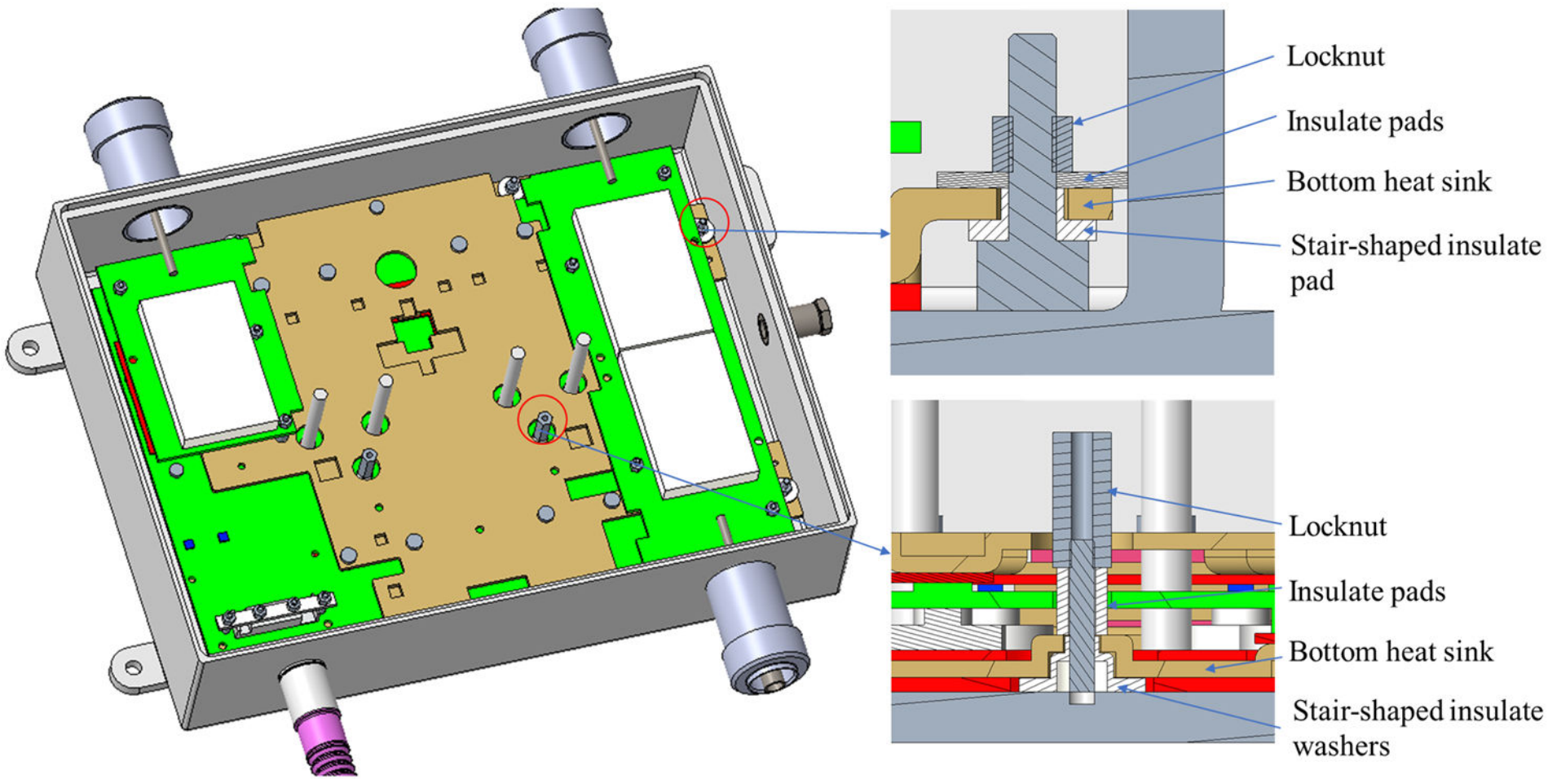

20-inch PMT underwater box

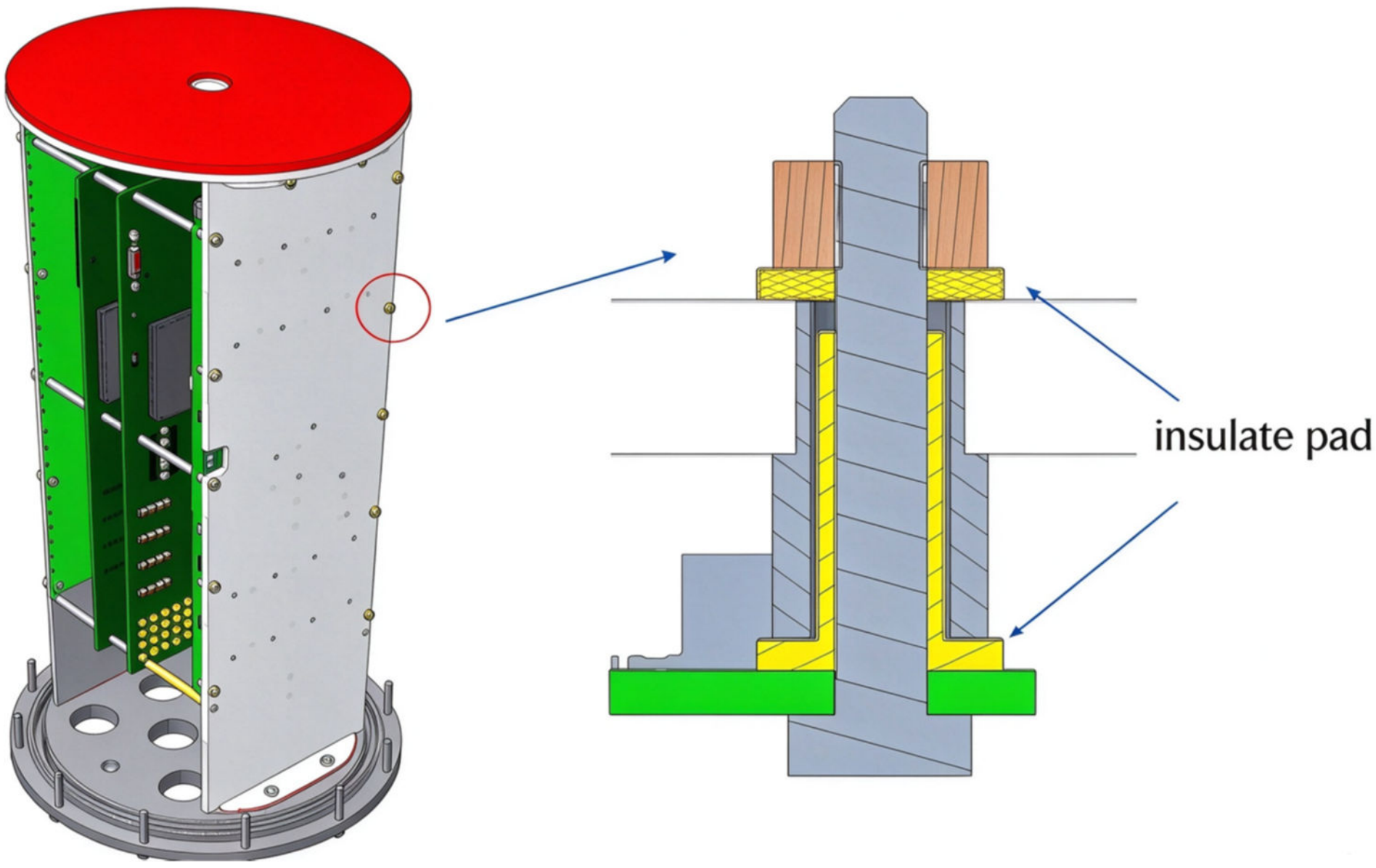

3-inch PMT underwater box

**Fig. 4** Grounding isolation structure of 20-inch PMT and 3-inch PMT underwater box

All electronic underwater boxes are made of stainless steel and are connected to the stainless-steel structure with metal screws. To avoid ground loops between the electronics in the underwater boxes and the stainless-steel structure, several custom insulation pads have been used in the electronic boxes, as shown in Figure 4 [11]. The entire GCU circuit and electronic underwater box are insulated. A large number of plastic (PTFE) gaskets and screws are used to fix circuit boards. The combination of thermal conductive silicone pad and copper plate is used to dissipate heat from electronics. The thermal conductive silicone pad can both dissipate heat and provide insulation.

The liquid scintillator and water filling systems use dirty ground and power. To avoid connection between the stainless-steel pipeline and the clean ground, the stainless-steel pipeline has been insulated during construction by one PTFE ring as shown in Figure 5. After the liquid scintillator and water are fully filled, the stainless-steel pipeline is no longer used. During JUNO operation, a small amount of water needs to be added to the water pool through another clean-PVC pipeline.

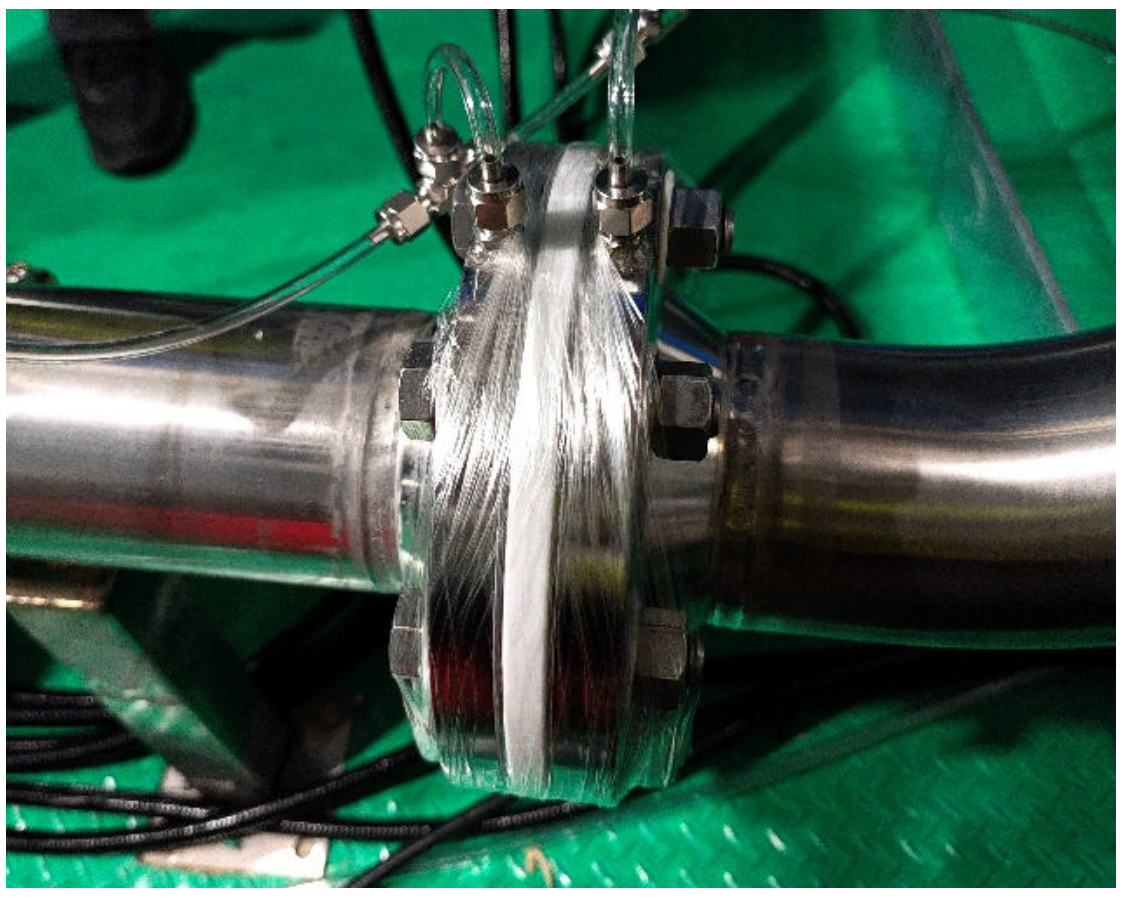

**Fig.5** Insulation structure of the filling systems pipeline.

A test was conducted to demonstrate the effectiveness of the design. The noise level of PMTs and their readout has been monitored over time, while other high-power devices connected to the dirty ground and power have been repeatedly cycled on and off. The monitored noise level remains stable and is not affected by the other high-power equipment.

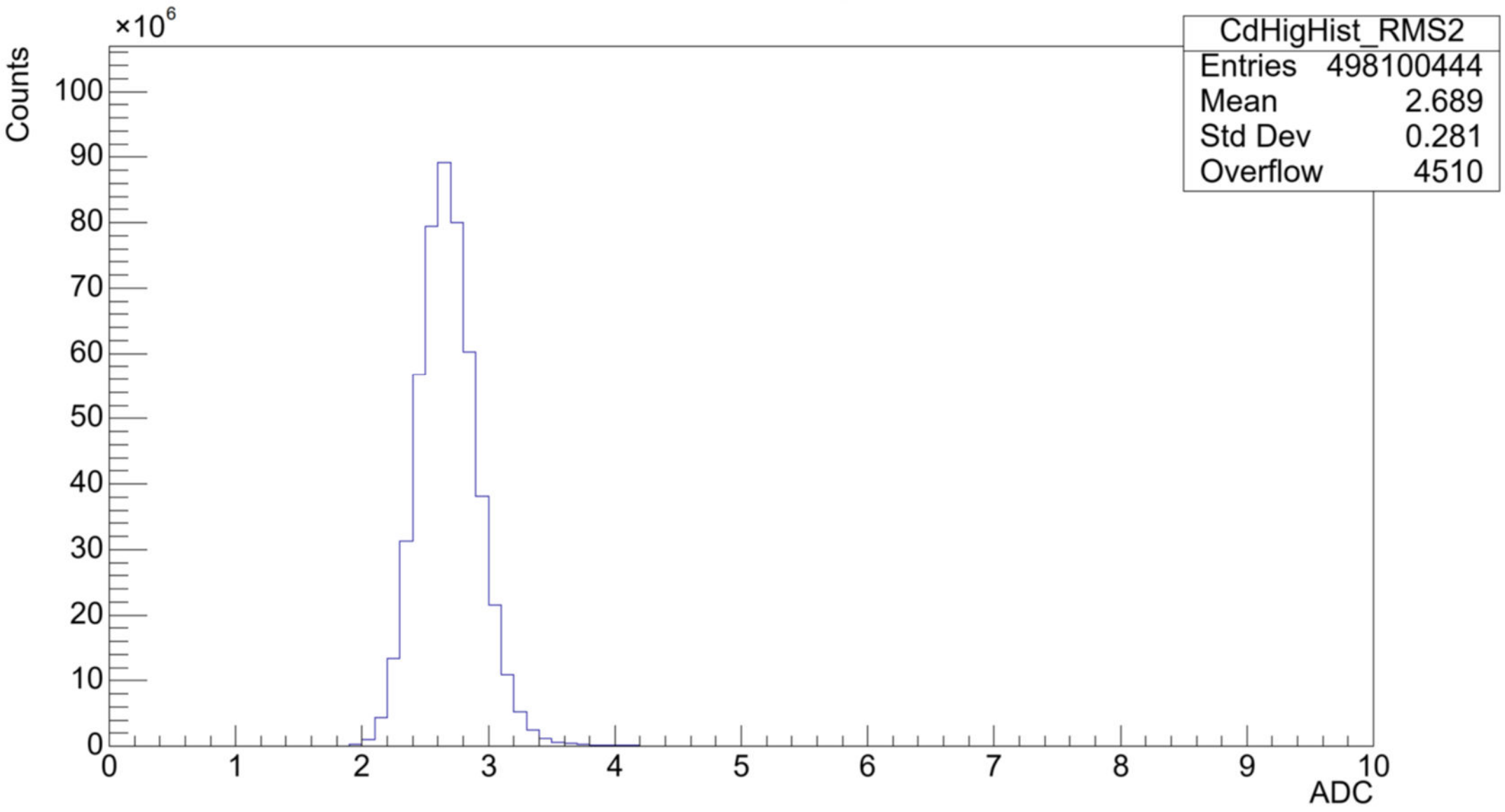

**Fig.6** Noise spectral density monitored on the baseline

By analysing the baseline standard deviation of 100 points from the actual waveform data during operation, the duration of the run is about 150 hours. The noise value is calculated and showed in Figure 6. As shown in the figure, the average baseline standard deviation in the range for single photoelectron measurement is 2.689 LSB, where each LSB equals $1.2/2^{14}$ V. After dividing by the gain of 0.55, the equivalent input noise is about 0.358 mV. The SNR is better than 20.9 when compared with the standard single photoelectron amplitude of 7.5 mV, meets the requirements of the system.

The resistance between the dirty ground and the clean ground has been measured to be about 15 ohms. The value of about 15 Ω is a DC low-resistance measurement, performed with a resistance meter between the clean-grounding bus and the dirty-grounding bus in the electronics room, with the detector filled and all services (power, signal cables, pipes) connected. It is a low-frequency DC resistance, not a complete isolation. The 15 Ω is large enough to prevent a low-frequency ground loop between the two grounding networks — there is no low-resistance path that would let the return current of the heavy equipment on the dirty network circulate into the clean network.

## 4. Low voltage power supply

Low-voltage power supplies are used to provide 36 V to the electronics underwater boxes. In total, 6681 channels are needed for the readout of 20-inch PMTs and 200 channels for the 3-inch PMTs. The low-voltage power supply also needs to provide 12 V to the back-end card equipment (BEC). JUNO is using commercially available power supplies to provide low-voltage to the PMT electronics. Low-voltage power supply at JUNO is a type of common-ground power supply. All the power supply channels have the return line connected to the clean ground in the electronics room. According to the installation requirements, 320 low-voltage power supplies are needed: 24 channels are used for underwater boxes and 1 channel is used to power the back-end card equipment. The important requirements are listed in Table 1.

**Table 1**. Specification of low voltage power supplies at JUNO

| Items | Requirements |
| --- | --- |
| Output voltage | 24 channels with 36 V for UWB; 1 channel with 12 V for BEC |
| Input voltage | 220 V AC |
| Output power | 40 W for large PMTs;60 W for small PMTs;100 W for BECs |
| Output voltage accuracy | ≤±1.8 V （5%） |
| Output voltage ripple | <200 mV for PMTs<br><100 mV for BECs |
| Efficiency | >85% |
| Monitor function | Voltage, current, fan speed and temperature. |
| Line regulation rate | ≤1% |
| Load regulation rate | ≤1% |
| Ramp up time | >20 ms, smooth and free of oscillations. |
| Ramp down time | <10 s |
| Hot backup module | Each channel has a hot backup output module, which automatically switches to the backup module when the main module fails |
| Size | Height <2U, installed in 19-inch racks |
| Communication protocol | TCP/IP |
| Protection function | Over-voltage protection;<br>Over-current protection;<br>Over-temperature protection; |

Phoenix classic plug-in connectors with 5.08 mm pitch have been chosen for low-voltage power supply. To guarantee continuous and stable operation in JUNO, each channel has two output modules: when the main output module fails, the backup module will automatically replace the broken one and guarantee operation. When switching between the main module and the backup module, the output of the power supply remains 36V within the regulation band, without interrupting the GCU operation. The low-voltage power supplies can be controlled and monitored by the Detector Control System (DCS). The DCS server interacts with the low-voltage power supply via TCP/IP. The power supplies provide protective shutdown: when the output voltage and current are above or below the allowed values, the channel will be shut down automatically and the DCS server will raise an alarm.

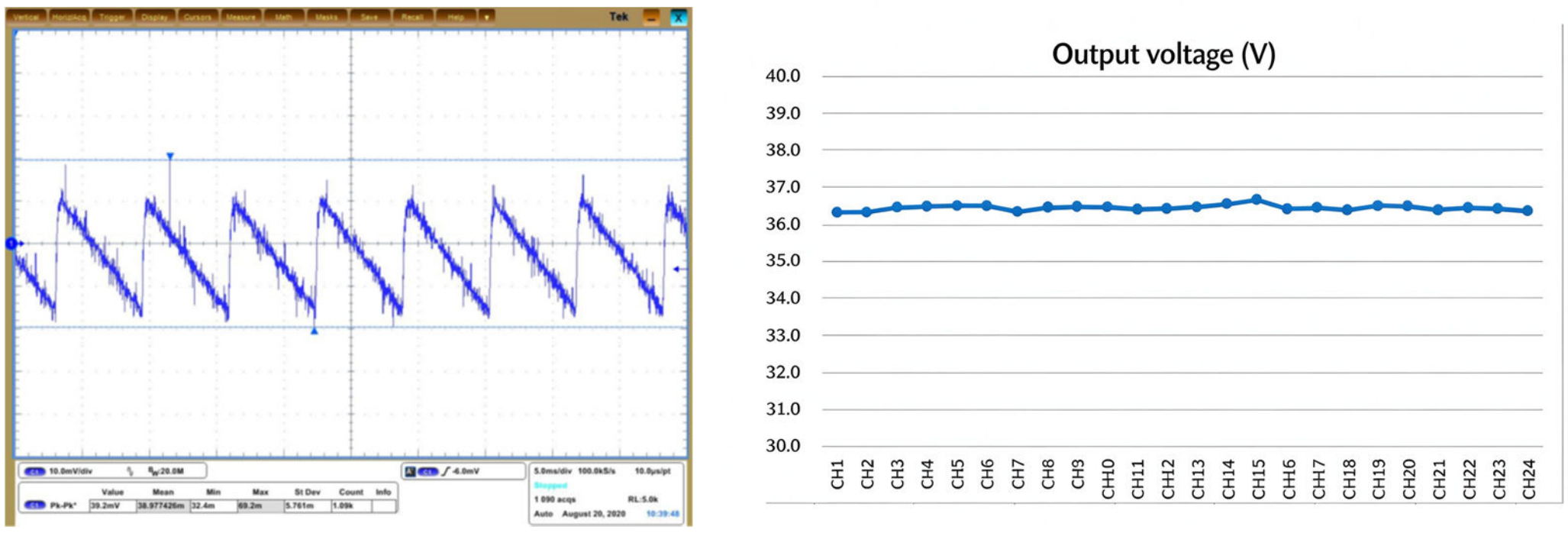

Output voltage ripple

Output voltage

**Fig. 7** Low voltage power supply test results

All the power supplies have been tested. The accuracy of the output voltage is 0.95%. The voltage ripple on the 36 V output is about 40 mV. The line regulation is 0.98% and the 0.89% is the load regulation measured over the current variation from no load to full load of one channel. These results have met the design specifications and the test results are shown in Figure 7.

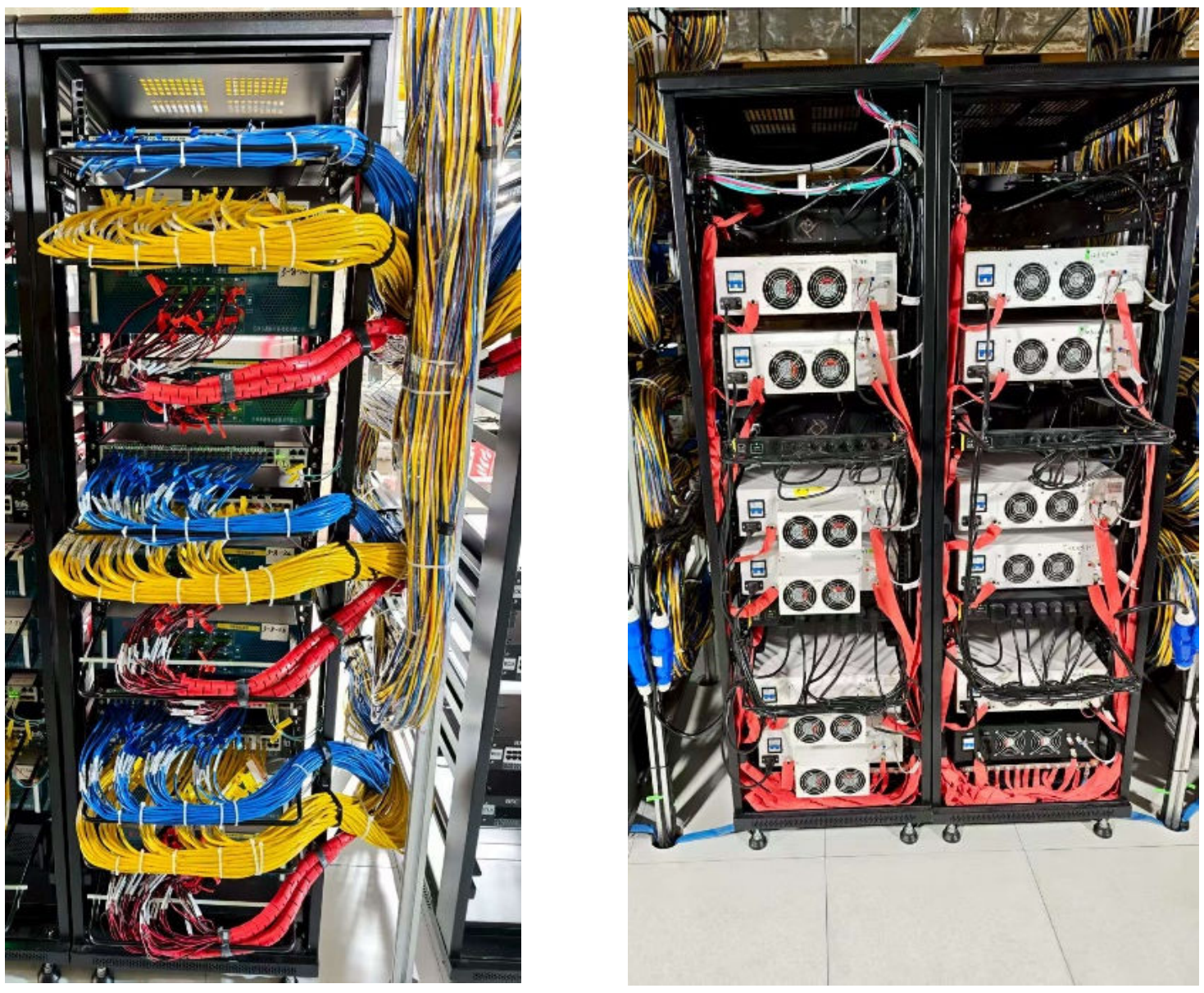

**Fig. 8** Electronics racks at JUNO

A facility in Kunshan was devoted to the mass production and long-term testing of the 20-inch PMT readout electronics. During the test, the assembled UWBs were located on shelves in a dedicated testing room. Four racks with power supplies, switches for the network connection, and the trigger electronics were tested as a small readout system. To test the stability and reliability of the low-voltage power supplies, each low-voltage power supply was operated with 24 UWBs and 1 BEC for seven days. After that, all low-voltage power supplies were sent to JUNO and installed in two electronics rooms. The grounding terminal of low-voltage supply is connected to the flat steel strip ground wire in the electronics room with the wide copper cable. The racks in the electronics room are shown in Fig. 8.

The impedance of a 100-meter cable is less than 2 ohms. Considering that the normal operating current is about 0.8 A, the voltage drops on the cable is about 1.6 V. The input range of the DC-DC chip in the underwater box is 24–38 V. Even with a 1.6 V voltage drop, the underwater box can still work normally. In addition, 36 V is also a safe voltage for humans. And the actual output power of each channel is 0.6 times the required value. The cooling air in each room comes from the ceiling and blows towards the front of the racks. All devices in the racks are equipped with fans inside, with airflow direction from front to back. Behind the racks, there are some return air outlets on the ceiling to take heat away. All devices in each electronics room generate approximately 50 kW of heat.

## Summary

All 320 power supplies have been installed in the racks, and the low-voltage system is operating properly. The implementation of electric power and grounding has been completed at JUNO. The PMT readout system uses different power and ground sources compared to other systems, effectively reducing the interference that other systems may cause to the PMT readout system.

## References

[1] A. Abusleme et al., Potential to identify neutrino mass ordering with reactor antineutrinos at JUNO, Chinese Physics C, 49(3):033104, 2025

[2] A. Abusleme et al., Sub-percent precision measurement of neutrino oscillation parameters with JUNO, Chinese Physics C, 46(12):123001, 2022

[3] Angel Abusleme et al. Real-time monitoring for the next core-collapse supernova in JUNO, JCAP, 01:057, 2024

[4] Angel Abusleme et al. Feasibility and physics potential of detecting 8B solar neutrinos at JUNO. Chinese Physics C, 45(2):023004, 2021.

[5] Adam, Thomas et al. “JUNO Conceptual Design Report.” *arXiv: Instrumentation and Detectors* (2015): 1-300.

[6] L.-J. Wen, M. He, Y.-F. Wang, J. Cao, S.-L. Liu, Y.-K. Heng, Z.-H. Qin, A quantitative approach to select PMTs for large detectors, Nucl. Instrum. Methods A 947 (2019) 162766.

[7] A. Abusleme, et al., Mass testing and characterization of 20-inch PMTs for JUNO, Eur. Phys. J. C 82 (12) (2022).

[8] M. Bellato, et al., Embedded readout electronics R&D for the large PMTs in the JUNO experiment, Nucl. Instrum. Methods A 985 (2021) 164600.

[9] Alberto Coppi, Beatrice Jelmini, et al. Mass testing of the JUNO experiment 20-inch PMT readout electronics[J]. Nuclear Instruments and Methods in Physics Research, A 1052 (2023) 168255.

[10] C. Cao, et al., Mass production and characterization of 3-inch PMTs for the JUNO experiment, Nucl. Instrum. Methods Phys. Res. A 1005 (2021) 165347.

[11] Wang, Y., Jiang, X., Hu, J. et al. Thermal management for the underwater frontend and readout electronics of JUNO 20-inch PMTs. Radiat Detect Technol Methods 7, 418–426 (2023).